\documentclass[12pt,a4paper]{article}
\usepackage[margin=25mm]{geometry}
\usepackage{amsmath}
\usepackage{setspace}
\usepackage{graphicx}
\usepackage{booktabs}
\usepackage{soul}
\usepackage{xcolor}
\usepackage[font={small,stretch=1},labelfont=bf,labelsep=period]{caption}
\usepackage[numbers,round,comma,sort&compress]{natbib}

\usepackage[hidelinks]{hyperref}

\makeatletter
\newcommand{\captionreferences}{}
\DeclareRobustCommand{\captioncite}[1]{%
  \begingroup\@fileswfalse\cite{#1}\endgroup
  \g@addto@macro\captionreferences{\nocite{#1}}}
\makeatother

\title{\Large Accurate and efficient finite-temperature molecular dynamics across materials with a universal interatomic potential}
\author{Jing Wu$^{1}$, Yinan Wang$^{1}$, Xiaoyang Wang$^{2}$,\\
Jiawei Huang$^{3}$, Shi Liu$^{4,5}$, Tiancheng Li$^{1,6}$,Han Wang$^{2,7,*}$\\[4pt]
\parbox{0.94\textwidth}{\centering\small
$^{1}$Artificial Intelligence for Science Institute, No.150 Chengfu Road, Haidian District, Beijing 100084, China\\
$^{2}$National Key Laboratory of Computational Physics, Institute of Applied Physics and Computational Mathematics, Fenghao East Road 2, Beijing 100094, P. R. China\\
$^{3}$Department of Physics, The Hong Kong University of Science and Technology, Clear Water Bay, Hong Kong, China\\
$^{4}$Key Laboratory for Quantum Materials of Zhejiang Province, Department of Physics, School of Science and Research Center for Industries of the Future, Westlake University, Hangzhou, Zhejiang 310030, China\\
$^{5}$Institute of Natural Sciences, Westlake Institute for Advanced Study, Hangzhou, Zhejiang 310024, China\\
$^{6}$State Key Laboratory of Nuclear Physics and Technology, School of Physics, Peking University, Beijing 100871, P. R.~China\\
$^{7}$HEDPS, CAPT, College of Engineering, Peking University, Beijing 100871, P. R. China\\
$^{*}$Corresponding author. Email: \texttt{wang.han@iapcm.ac.cn}}}
\date{}

\begin{document}

\begin{singlespace}
\maketitle
\end{singlespace}

\section*{Abstract}

Finite-temperature molecular dynamics requires accurate interatomic potentials and extensive sampling.
Here we introduce DPA4-OpenMD, a universal machine-learning interatomic potential for such simulations.
Its open training dataset, OpenMD, spans 83 elements and combines chemically diverse crystals from databases and structure searches with configurations selected from molecular dynamics trajectories of these crystals at 50--4000~K and 0--10~GPa.
Although OpenMD contains only 3.1 million configurations labeled using density functional theory, 97\% fewer than in the OMat24 training set, DPA4-OpenMD generally matches or outperforms its OMat24-trained counterpart and other universal potentials in tests of defect energetics, solid--solid phase transitions, melting points and lattice thermal conductivity.
In a single-GPU benchmark, it achieves 4.3--19.5 times the estimated saturated throughput of MACE-OMat, PET-MAD and MatterSim and accommodates at least twice as many atoms.
We use DPA4-OpenMD to screen scandium nitride alloys for low lattice thermal conductivity, identifying tantalum as the most effective of five proposed dopants.
The fine-tuned model predicts lithium self-diffusion coefficients directly from room-temperature simulations of solid electrolytes, revealing microscopic migration pathways.
The accuracy and computational efficiency of DPA4-OpenMD make it practical to predict how material properties vary with composition, temperature and pressure across diverse materials, and to identify the atomic processes that drive those changes.

\section*{Introduction}

Molecular dynamics (MD) reveals the atomic mechanisms that govern structural transformations and transport in materials under processing and operating conditions.
Simulations have linked fast ion transport in solid electrolytes to concerted ion migration~\cite{He17SIC} and shown how interstitial defects facilitate domain-wall nucleation in ferroelectric hafnia~\cite{Zhu2025Hafnia}.
Predicting how material properties vary with composition, temperature and pressure requires interatomic potentials that accurately describe thermally distorted, defective and disordered environments and are efficient enough for extensive sampling at each condition.

Machine-learning interatomic potentials (MLIPs) approximate first-principles energies and forces, typically obtained from density functional theory (DFT), at substantially lower cost~\cite{Behler07p146401,Bartok2010GAP,Bartok13p184115,Shapeev2016MTP,Zhang18p143001}.
Universal MLIPs extend this approach across chemical compositions, reducing the need for a separate potential for each material~\cite{Chen22p718,Deng23p1031,Batatia2025MACEMP0}.
To represent configurations away from equilibrium, OMat24 includes perturbed structures and first-principles MD trajectories~\cite{BarrosoLuque24OMat24}, MatterSim samples broad temperature and pressure ranges~\cite{Yang24MatterSim}, and the MAD dataset used by PET-MAD augments crystals through random atomic displacements and species reassignment~\cite{Mazitov25PETMAD}.
For three phases of Li$_3$PS$_4$, PET-MAD predicts ionic conductivities close to those obtained with a potential trained specifically for this electrolyte~\cite{Mazitov25PETMAD}.
However, room-temperature ionic conductivities extrapolated for Li$_7$P$_3$S$_{11}$ differ by more than an order of magnitude across models~\cite{Fragapane2026LiPS}, and some universal MLIPs miss the tetragonal-to-cubic transition in PbTiO$_3$ on heating~\cite{Li2025Perovskites}.
Models with similar accuracy on finite-temperature benchmarks can also differ severalfold in time per MD step~\cite{Gawkowski2026DynaMat}.
For a fixed computational budget, this cost limits how many compositions or thermodynamic conditions can be compared at a given sampling precision.

Here we introduce DPA4-OpenMD, a universal MLIP that improves predictions of finite-temperature properties across materials while supporting faster MD and larger simulation cells.
To build our open training dataset OpenMD, we use crystals from databases and structure searches as starting points for MD at different temperatures and pressures.
We select configurations from these trajectories for DFT labeling and combine them with OpenCSP~\cite{Wang25OpenCSP} and a subset of MPtrj~\cite{Deng23p1031}.
Trained on about 97\% fewer labeled configurations, DPA4-OpenMD matches or outperforms its OMat24-trained counterpart (DPA4-OMat)~\cite{DeepModeling26DPA4OMat,Li26DPA4} on most benchmarks.
Compared with other universal MLIPs, DPA4-OpenMD more closely reproduces DFT energy profiles along several defect migration paths and better captures solid--solid phase transitions driven by changes in temperature or pressure.
It also gives the lowest overall melting-point error among the five models tested and predicts lattice thermal conductivity with accuracy comparable to that of MACE-OMat.
In single-GPU tests on the solid electrolyte Li$_7$La$_3$Zr$_2$O$_{12}$ (LLZO), DPA4-OpenMD reaches an estimated saturated throughput 4.3--19.5 times that of MACE-OMat, PET-MAD and MatterSim and accommodates at least twice as many atoms as any of the three.

Two applications illustrate direct use and fine-tuning of DPA4-OpenMD.
In a screen of five dopants using at least 120~ns of production MD across 25 alloy compositions, Ta-doped ScN has the lowest predicted lattice thermal conductivity, making it a promising candidate for experimental testing.
In solid electrolytes, the simulated pathways connect experimentally identified lithium sites in the three-dimensional garnet network of Ta-substituted Li$_7$La$_3$Zr$_2$O$_{12}$, along the $c$-axis channels of Li$_{10}$GeP$_2$S$_{12}$ and within the octahedral cages of Li$_6$PS$_5$Cl~\cite{Kataoka2019TaLLZO,Kuhn2013LGPSStructure,Tout2025LPSC}.
Fine-tuning DPA4-OpenMD on 10\% of the PBEsol-labeled electrolyte data brings room-temperature lithium self-diffusion coefficients closer to experiment in all three solid electrolytes tested.

\section*{Results}
\subsection*{A data and model framework for finite-temperature materials simulation}

\begin{figure}[!t]
\centering
\includegraphics[width=\textwidth]{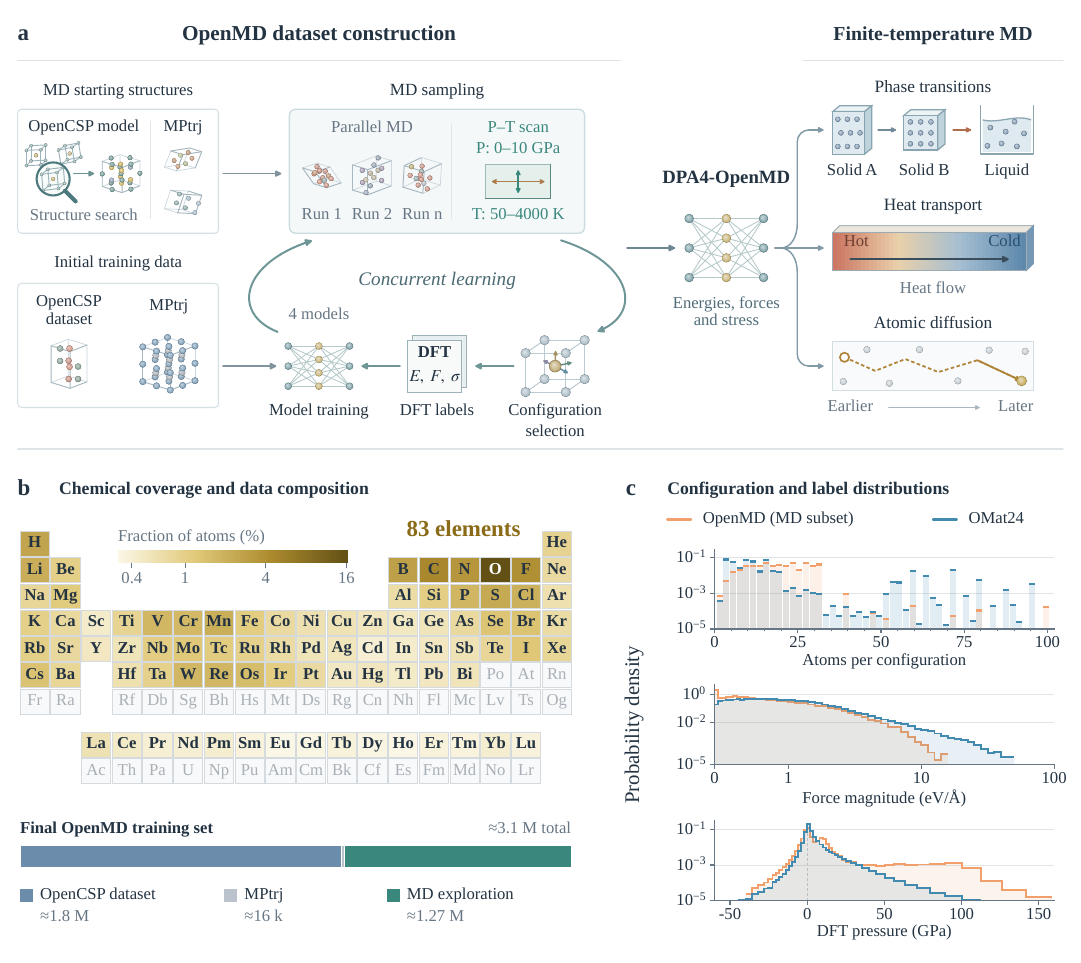}
\caption{\textbf{A data and model framework for finite-temperature materials MD simulation.}
\textbf{a,} Existing labeled structures and MD exploration from diverse crystalline starting points are combined through concurrent learning to construct OpenMD.
Training DPA4 on OpenMD yields a potential for phase transitions, heat transport and atomic diffusion.
\textbf{b,} Elemental atom fractions on a logarithmic colour scale and approximate configuration counts by source in the combined training set.
\textbf{c,} Distributions of atoms per configuration, DFT atomic-force magnitudes and DFT-derived pressures for the labeled MD-generated OpenMD subset and OMat24.
Statistical procedures are described in Methods.}
\label{fig:framework}
\end{figure}

We construct OpenMD to capture how local atomic environments vary across crystal structures and compositions and how they evolve within a given material at finite temperature (Fig.~\ref{fig:framework}a).
The OpenCSP dataset~\cite{Wang25OpenCSP} and a subset of MPtrj~\cite{Deng23p1031} provide the initial labeled training data.
To broaden the range of starting structures for MD, we supplement crystals drawn from these two sources with 28,000 structures identified in CALYPSO~\cite{Wang12CALYPSO} searches using the OpenCSP model.
Across simulations at 50--4000~K and 0--10~GPa, we sample thermal distortions of the starting crystals as well as atomic rearrangements that give rise to disordered environments.
In successive rounds of concurrent learning~\cite{Zhang19p023804,Zhang20p107206}, disagreement among the force predictions of four models guides the selection of trajectory frames for DFT labeling.
We train DPA4-OpenMD on the resulting dataset using DPA4-Mini~\cite{Li26DPA4}, a compact equivariant architecture that captures the angular dependence of local interactions while keeping the cost of repeated force evaluations low enough for extensive MD sampling (\hyperref[sec:methods]{Methods}).

Of the 3.1 million labeled configurations in OpenMD, 1.27 million (about 41\%) were selected from MD trajectories (Fig.~\ref{fig:framework}b).
Oxygen, present in 48\% of the distinct compositions sampled from the Inorganic Crystal Structure Database (ICSD)~\cite{Venkatraman2022Databases}, is the most abundant of the 83 elements in OpenMD, accounting for 16.6\% of all atoms.
The labeled MD subset has a larger median cell size than OMat24 (20 versus 12 atoms) and a shorter tail toward large cells (Fig.~\ref{fig:framework}c).
In the force samples, 10.6\% of atoms in the MD subset have DFT force magnitudes below 0.05~eV~\AA$^{-1}$, compared with 1.0\% in OMat24.
The MD subset also samples more configurations at high positive DFT pressures, with the 95th percentile reaching 67.1~GPa compared with 16.8~GPa in OMat24.

The full OpenMD training set contains about 3\% as many labeled configurations as the 100.6 million used to train DPA4-OMat~\cite{DeepModeling26DPA4OMat}.
With the DPA4-Mini architecture held fixed, we assess how closely DPA4-OpenMD and DPA4-OMat reproduce DFT energy profiles for defects and reference data for solid--solid phase transitions, melting points and lattice thermal conductivity.
We also evaluate MACE-OMat across these properties and PET-MAD and MatterSim on the defect and phase benchmarks.
For DPA4-OpenMD and these three alternatives, we measure throughput and the largest LLZO supercell each model can accommodate on a single GPU.

\subsection*{Defect energetics and migration pathways}

\begin{figure}[!t]
\centering
\includegraphics[width=\textwidth]{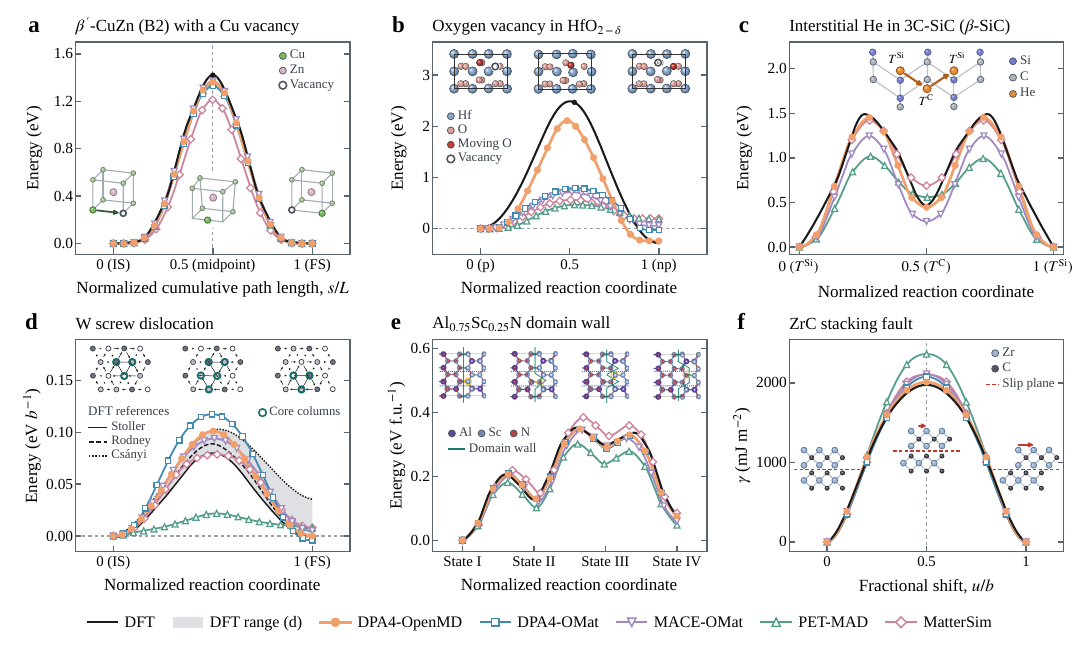}
\caption{\textbf{Energy profiles for point, line and planar defects.}
\textbf{a,} Cu-vacancy migration in ordered $\beta^\prime$-CuZn (B2).
\textbf{b,} Oxygen-vacancy migration from a polar site ($V_{\rm O}^{\rm p}$) to a non-polar site ($V_{\rm O}^{\rm np}$) in $Pca2_1$ HfO$_{2-\delta}$, with $\delta=0.0625$.
\textbf{c,} Interstitial He migration in 3C-SiC ($\beta$-SiC) along the $T^{\rm Si}\!\rightarrow T^{\rm C}\!\rightarrow T^{\rm Si}$ path.
\textbf{d,} Peierls energy profile for screw-dislocation motion in W.
\textbf{e,} Domain-wall migration in wurtzite Al$_{0.75}$Sc$_{0.25}$N.
\textbf{f,} Generalized stacking-fault energy in ZrC.
We compare the five universal MLIPs with our DFT results in \textbf{a} and \textbf{f} and with published DFT results in \textbf{b}--\textbf{e}~\captioncite{Wu23p144102,eddin2012first,szlachta2014accuracy,ventelon2013ab,samolyuk2013influence,huang2026atomistic}.
The insets show the corresponding atomic rearrangements.
In \textbf{d}, gray shading shows the range of energies from the three DFT references at each point along the path.
Energies are relative to the initial configuration.
Values in \textbf{a}, \textbf{b} and \textbf{c} are in eV per simulation cell, and those in \textbf{e} are in eV per formula unit.
Energies in \textbf{d} are normalized by the Burgers-vector length $b$, and those in \textbf{f} by unit area.
}
\label{fig:defect-energetics}
\end{figure}

At finite temperature, defect motion and rearrangement can control transport, polarization switching and plastic deformation in real materials.
Describing these processes requires accurate energy differences between defect configurations and barriers along the paths connecting them.
For vacancy and interstitial migration, screw-dislocation glide and domain-wall motion, we optimize the paths independently with each MLIP using the nudged elastic band (NEB) method and compare the resulting energy profiles with DFT (Fig.~\ref{fig:defect-energetics}a--e).
For shear in ZrC, we compare generalized stacking-fault energies at the same imposed displacements after relaxing the atomic coordinates with each model (Fig.~\ref{fig:defect-energetics}f and \hyperref[sec:methods]{Methods}).

In ordered $\beta^\prime$-CuZn (B2), a Cu vacancy migrates between equivalent sites on the Cu sublattice when a neighboring Cu atom hops into the vacancy (Fig.~\ref{fig:defect-energetics}a).
All five MLIPs reproduce the nearly degenerate endpoints and the single maximum near the midpoint of the DFT energy profile.
DPA4-OpenMD predicts a migration barrier of 1.36~eV compared with 1.42~eV from DFT.
DPA4-OMat, MACE-OMat and PET-MAD give similar barriers of 1.33--1.37~eV, while MatterSim gives the lowest barrier at 1.21~eV.

In ferroelectric HfO$_2$, oxygen atoms have three Hf neighbors at polar sites (p) and four at non-polar sites (np).
We consider three paths for oxygen-vacancy migration, one between polar sites ($\mathrm{p}\!\to\!\mathrm{p}$), one between non-polar sites ($\mathrm{np}\!\to\!\mathrm{np}$) and one from a polar to a non-polar site ($\mathrm{p}\!\to\!\mathrm{np}$).
In the $\mathrm{p}\!\to\!\mathrm{np}$ hop shown in Fig.~\ref{fig:defect-energetics}b, an oxygen atom leaves a non-polar site to fill the vacant polar site.
DFT places this final configuration 0.28~eV below the initial one and predicts a single migration barrier of 2.47~eV~\cite{Wu23p144102}.
DPA4-OpenMD favors the non-polar site by 0.24~eV and predicts a barrier of 2.11~eV, compared with 0.80~eV for the same DPA4 architecture trained on OMat24.
MACE-OMat, PET-MAD and MatterSim favor the polar site and predict barriers of 0.47--0.71~eV, well below the DFT value.
The DFT barriers increase in the order $\mathrm{p}\!\to\!\mathrm{p}$, $\mathrm{np}\!\to\!\mathrm{np}$ and $\mathrm{p}\!\to\!\mathrm{np}$ (Supplementary Fig.~S1).
DPA4-OMat, MACE-OMat and MatterSim assign the lowest barrier to $\mathrm{p}\!\to\!\mathrm{np}$, and PET-MAD also places $\mathrm{p}\!\to\!\mathrm{np}$ below $\mathrm{p}\!\to\!\mathrm{p}$ in its two converged calculations.
Although DPA4-OpenMD underestimates each barrier by about 0.4~eV, it is the only MLIP tested that reproduces the DFT ordering.

In 3C-SiC, interstitial He moves between two equivalent Si-coordinated tetrahedral sites ($T^{\rm Si}$) through a metastable C-coordinated tetrahedral site ($T^{\rm C}$, Fig.~\ref{fig:defect-energetics}c).
In the DFT profile, the two maxima lie 1.49~eV above the $T^{\rm Si}$ endpoints and the intervening minimum lies 0.47~eV above them~\cite{eddin2012first}.
The barrier for He to leave $T^{\rm C}$ for the next $T^{\rm Si}$ site is therefore 1.02~eV.
DPA4-OpenMD predicts an entry barrier of 1.45~eV and places $T^{\rm C}$ 0.45~eV above $T^{\rm Si}$.
MatterSim gives a similar entry barrier of 1.42~eV but places $T^{\rm C}$ 0.69~eV above $T^{\rm Si}$, reducing the exit barrier to 0.73~eV.
MACE-OMat and PET-MAD also resolve the intermediate minimum but underestimate the entry barrier by 0.24 and 0.47~eV, respectively.
The DPA4-OMat NEB calculation did not reach force convergence.

Dislocation motion and stacking faults extend the assessment to energy scales relevant to plastic deformation.
For screw-dislocation motion in W, DPA4-OpenMD predicts a Peierls barrier of 0.101~eV/$b$, where $b$ is the Burgers-vector magnitude (Fig.~\ref{fig:defect-energetics}d).
This barrier lies near the upper end of the 0.080--0.102~eV/$b$ range spanned by the three DFT references~\cite{szlachta2014accuracy,ventelon2013ab,samolyuk2013influence}, whereas the DPA4-OMat barrier of 0.118~eV/$b$ lies above it.
MACE-OMat also gives a barrier within the DFT range, while MatterSim gives 0.079~eV/$b$, just below its lower bound.
PET-MAD predicts a barrier of only 0.022~eV/$b$.

We evaluate domain-wall migration in wurtzite Al$_{0.75}$Sc$_{0.25}$N along the switching pathway identified by Huang et al.~\cite{huang2026atomistic} (Fig.~\ref{fig:defect-energetics}e).
The wall advances as neighboring atomic columns reverse polarity in succession, with the cations and nitrogen atoms moving in opposite directions along the polar axis.
The first two reversals cross comparable DFT barriers and leave the wall progressively rougher and higher in energy (states I--III).
The third restores a locally flat segment (state IV).
For this final reversal, DPA4-OpenMD predicts a barrier only 18\% as high as that for the preceding step, compared with 17\% in DFT and 19\% with DPA4-OMat.
Relative to state I, MatterSim overestimates the energies of all three maxima and both intervening minima, whereas PET-MAD underestimates them.

For shear in ZrC, DPA4-OpenMD reproduces the generalized stacking-fault energy profile and predicts an unstable stacking-fault energy of 2010~mJ/m$^2$, 1.7\% above the DFT value of 1976~mJ/m$^2$ (Fig.~\ref{fig:defect-energetics}f).
DPA4-OMat overestimates this energy by 5.2\%, while PET-MAD gives the largest overestimate among the five models (19.6\%).

\subsection*{Phase transitions and lattice thermal conductivity}

\begin{figure}[!t]
\centering
\includegraphics[width=\textwidth]{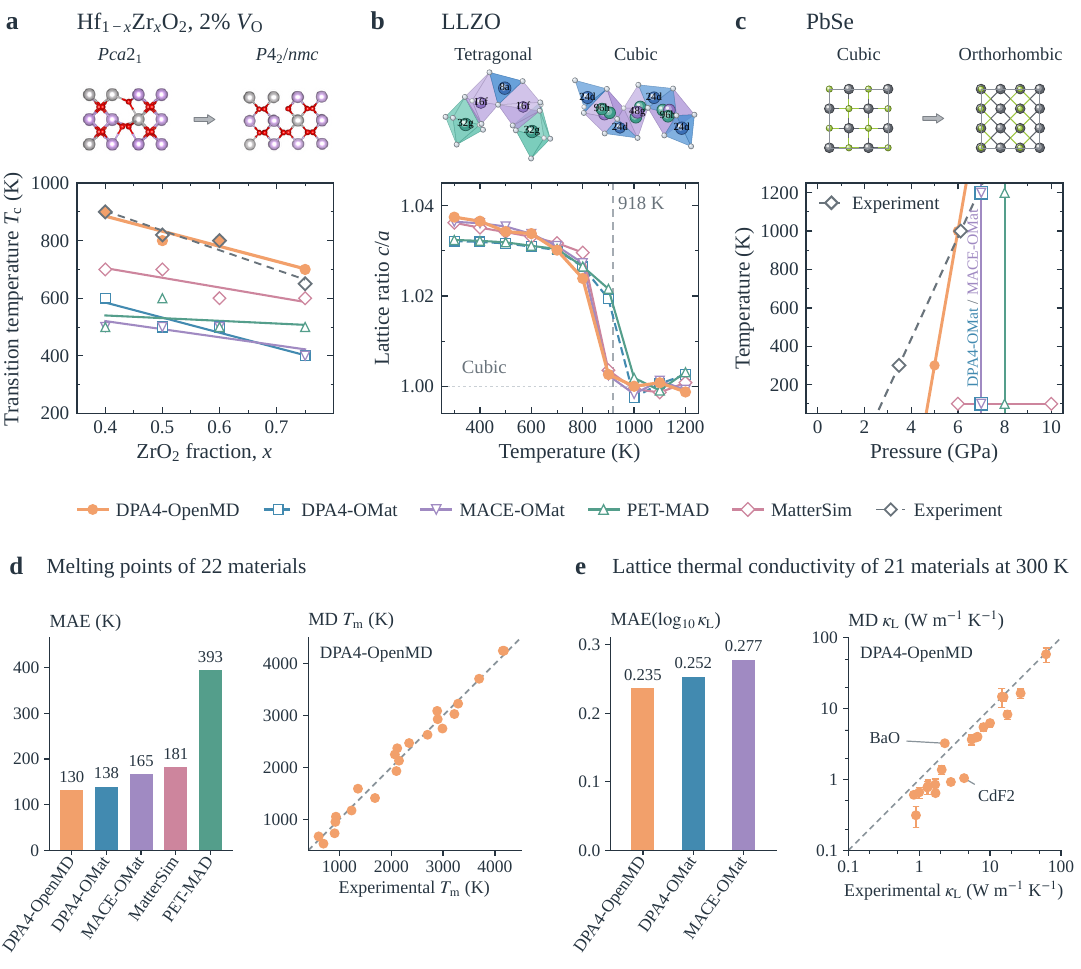}
\caption{\textbf{Phase transitions and lattice thermal conductivity.}
\textbf{a,} Transition temperatures in Hf$_{1-x}$Zr$_x$O$_2$ solid solutions predicted by five machine-learning interatomic potentials at 2\% oxygen vacancies, compared with the experimental composition series as a function of ZrO$_2$ fraction.
Markers show the supplied data, and lines are separate least-squares linear fits for each model and experiment, serving as visual guides.
Experimental points are shown at $x=0.4$, 0.5, 0.6 and 0.75, with a dashed fit; the experimental vacancy concentration is unknown.
The schematics show representative polar $Pca2_1$ and tetragonal $P4_2/nmc$ structures.
\textbf{b,} Lattice ratio $c/a$ tracking the tetragonal-to-cubic transition in Li$_7$La$_3$Zr$_2$O$_{12}$ (LLZO), with representative Li-site environments above.
The dashed line in \textbf{b} marks the experimental heating transition at 918~K.
\textbf{c,} Pressure--temperature transition diagram for PbSe, with orthorhombic and cubic structures above.
Markers denote the reported transition points, and straight lines serve as visual guides.
DPA4-OMat and MACE-OMat share the line at 7~GPa.
\textbf{d,} Mean absolute errors (MAEs) in melting temperature for five models across 22 materials.
\textbf{e,} MAEs in $\log_{10}\kappa_{\mathrm{L}}$ for three models across 21 crystals at 300~K.
In \textbf{d,e}, the adjoining plots compare DPA4-OpenMD predictions with experiment, with dashed lines denoting exact agreement.
Conductivity error bars reproduce the uncertainties supplied in the source table.}
\label{fig:phase-melting}
\end{figure}

Phase transitions test whether a potential captures structural stability as thermal fluctuations and pressure change the competition between phases.
We examine heating-induced phase transitions in oxygen-deficient Hf$_{1-x}$Zr$_x$O$_2$ solid solutions and LLZO, and pressure-induced changes in PbSe, then compare melting temperatures for 22 materials and lattice thermal conductivities for 21 crystals with experiment (Fig.~\ref{fig:phase-melting}).

In Hf$_{1-x}$Zr$_x$O$_2$ thin films, increasing the Zr fraction $x$ from 0.4 to 0.75 lowers the transition temperature $T_\mathrm{c}$ from the polar orthorhombic phase to the nonpolar tetragonal phase by approximately 250~K~\cite{schroeder2022temperature}.
In heating simulations at a fixed oxygen-vacancy concentration of 2\%, all five MLIPs predict this $Pca2_1 \rightarrow P4_2/nmc$ transition across the four compositions examined (Fig.~\ref{fig:phase-melting}a).
DPA4-OpenMD gives the closest overall agreement with the experimental transition temperatures, whereas the other four models systematically underestimate $T_\mathrm{c}$.
DPA4-OMat, in particular, predicts transition temperatures 300~K below those of DPA4-OpenMD at all four compositions.
Despite this offset, the two DPA4 models most closely reproduce the experimental composition dependence of $T_\mathrm{c}$.
Linear fits yield a decrease of 52~K per 0.1 increase in $x$ for both models, compared with approximately 68~K in experiment and 9--34~K for the other three models.

The two DPA4 models differ markedly, however, in their predictions of how oxygen vacancies affect $T_\mathrm{c}$.
At each of the four Zr fractions, increasing the oxygen-vacancy concentration from 0 to 6\% lowers $T_\mathrm{c}$ by approximately 200~K with DPA4-OpenMD, compared with at least 500~K with DPA4-OMat and the other three MLIPs (Supplementary Fig.~S2).
Although the oxygen-vacancy concentrations in the experimental films were not quantified, Schroeder et al.~\cite{schroeder2022temperature} observed a 200--300~K decrease in $T_\mathrm{c}$ in Hf$_{0.5}$Zr$_{0.5}$O$_2$ films upon shortening the ozone exposure during growth, which they associated with increased oxygen deficiency.
Their DFT free-energy calculations for HfO$_2$ and ZrO$_2$ predict a decrease of approximately 200~K upon introducing 6\% oxygen vacancies, consistent in magnitude with the DPA4-OpenMD predictions for the solid solutions.

The tetragonal-to-cubic transition in Li$_7$La$_3$Zr$_2$O$_{12}$ (LLZO) provides a case in which the model predictions are more closely grouped (Fig.~\ref{fig:phase-melting}b).
DPA4-OpenMD, MACE-OMat and MatterSim reach $c/a\simeq1$ at about 900~K, close to the experimental heating transition near 918~K reported for undoped LLZO protected from humidity~\cite{Larraz2013LLZO}.
DPA4-OMat and PET-MAD retain a clear tetragonal distortion at 900~K and reach the cubic regime at about 1000~K.

PbSe tests whether the models capture the temperature and pressure dependence of the transition between the cubic rock-salt phase ($Fm\bar{3}m$) and the orthorhombic phase ($Cmcm$) (Fig.~\ref{fig:phase-melting}c).
Experimentally, the cubic-to-orthorhombic transition begins near 3.48~GPa during compression at 300~K, whereas the reverse orthorhombic-to-cubic transition begins near 6.12~GPa during decompression at 1000~K~\cite{Wang2015PbSe}.
The two experimental reference points therefore represent transition onsets measured along different pressure paths.
The line connecting the experimental points indicates only a tentative phase-boundary trend inferred from these observations.
The transition pressure predicted by DPA4-OpenMD increases from 5~GPa at 300~K to 6~GPa at 1000~K, consistent with the increasing trend inferred from the experimental observations.
Within the resolution of the temperature and pressure scans, DPA4-OMat and MACE-OMat instead predict a temperature-independent transition pressure of 7~GPa over 100--1200~K, while PET-MAD gives 8~GPa with no detectable temperature dependence.
MatterSim places both reported transition points at the lower temperature limit of the scan, 100~K, at pressures of 6 and 10~GPa, also failing to capture the experimental trend.
DPA4-OpenMD is therefore the only evaluated model to reproduce the qualitative increase in phase-transition pressure with temperature observed experimentally.

Melting extends the assessment to competition between ordered and disordered phases across a broader range of chemistries.
We use solid--liquid coexistence MD~\cite{Morris1994Melting,MorrisSong2002Coexistence} to compare five models on a common set of 22 materials comprising ten elements, four oxides, three carbides and five alloys (Fig.~\ref{fig:phase-melting}d).
The reference melting temperatures span 600--4173~K.
DPA4-OpenMD has the lowest mean absolute error (MAE) at 130~K, compared with 138~K for DPA4-OMat and 165--393~K for the other three models (Supplementary Fig.~S3 and Table~S2).
The lower aggregate error is accompanied by material-dependent residual deviations, with the largest DPA4-OpenMD errors occurring for Si, TiO$_2$ and ZrO$_2$ at 277, 254 and 238~K, respectively.

We next test lattice heat transport at 300~K in 21 crystals comprising 12 halides, four oxides, three chalcogenides, one antimonide (Mg$_{3}$Sb$_{2}$) and one hydride (Fig.~\ref{fig:phase-melting}e).
Only DPA4-OpenMD, DPA4-OMat and MACE-OMat are included in this Green--Kubo comparison.
MatterSim's low inference throughput makes the long production trajectories computationally costly, while the PET-MAD calculator does not provide the per-atom virial decomposition required to calculate the heat current.
The experimental conductivities span 0.84--61.7~W~m$^{-1}$~K$^{-1}$, so we evaluate errors on a logarithmic scale to compare relative deviations across materials.
DPA4-OpenMD achieves the lowest $\mathrm{MAE}(\log_{10}\kappa)$ of 0.235, compared with 0.252 for DPA4-OMat and 0.277 for MACE-OMat.
This corresponds to an approximately 6.7\% reduction in logarithmic error relative to DPA4 trained on OMat24, extending the benefit of the OpenMD data scheme to heat transport.
All three models underestimate the same 19 crystals and overestimate BaO, while DPA4-OpenMD and DPA4-OMat also overestimate LiH.
DPA4-OpenMD gives its largest relative underestimate for CdF$_2$, predicting a conductivity of 1.046~W~m$^{-1}$~K$^{-1}$ compared with the experimental value of 4.3~W~m$^{-1}$~K$^{-1}$ (Supplementary Fig.~S4 and Table~S3).

\subsection*{Enabling practical finite-temperature simulations}
\label{sec:practicality}

\begin{figure}[!t]
\centering
\includegraphics[width=\textwidth]{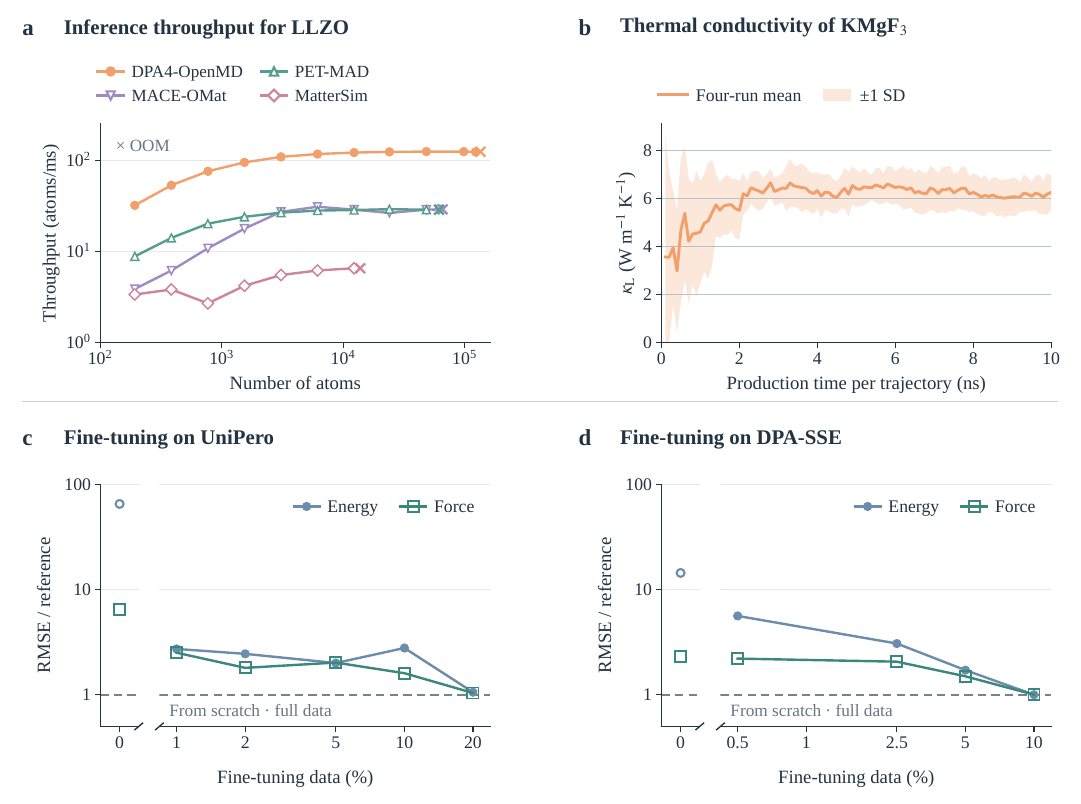}
\caption{\textbf{Computational throughput, sampling uncertainty and fine-tuning data efficiency.}
\textbf{a,} Throughput for energy and force evaluation in LLZO supercells on a single NVIDIA H20 GPU.
Crosses mark system sizes that exceeded GPU memory.
\textbf{b,} Lattice thermal conductivity of KMgF$_3$ at 300~K versus production time per trajectory.
The curve and shaded band show the mean and $\pm$1 sample standard deviation across four independent trajectories.
\textbf{c,d,} Energy and force root-mean-square errors for DPA4-OpenMD fine-tuned on subsets of UniPero (\textbf{c}) and DPA-SSE (\textbf{d}).
Each error is normalized to the corresponding error of a model trained from scratch on the full dataset (dashed line at unity).
The 0\% points denote the pretrained model.}
\label{fig:practicality}
\end{figure}

Practical finite-temperature simulations require efficient force evaluation for extensive sampling and a route to improving accuracy for specific materials.
We examine the throughput of DPA4-OpenMD, the sampling time needed to estimate lattice thermal conductivity and the data required for fine-tuning (Fig.~\ref{fig:practicality}).

For LLZO supercells of 24,000--122,880 atoms, DPA4-OpenMD sustains an energy and force inference throughput of 123.7--124.6~atoms~ms$^{-1}$ on a single NVIDIA H20 GPU (Fig.~\ref{fig:practicality}a).
Its estimated saturated throughput is 4.3 times that of either MACE-OMat or PET-MAD and 19.5 times that of MatterSim (Methods).
At the largest successful sizes, DPA4-OpenMD handles approximately 2.0, 2.5 and 10 times as many atoms as MACE-OMat, PET-MAD and MatterSim, respectively (Supplementary Table~S4).

Higher MD throughput allows us to average the heat-current autocorrelation over more time origins within a fixed GPU budget, reducing the sampling uncertainty in the estimated lattice thermal conductivity.
At a fixed correlation cutoff time, halving the relative statistical uncertainty of a Green--Kubo conductivity estimate requires roughly four times as much production sampling~\cite{Wang2017ThermalUncertainty}.
For KMgF$_3$, extending each of four trajectories from 1 to 10~ns reduces the estimated standard error of the mean lattice thermal conductivity from 1.06 to 0.37~W~m$^{-1}$~K$^{-1}$ (Fig.~\ref{fig:practicality}b).

The preceding benchmarks demonstrate the direct application of the universal MLIP DPA4-OpenMD across diverse materials.
Some applications nevertheless require more accurate predictions of specific properties or adaptation to a different exchange--correlation functional.
In these cases, a universal MLIP provides a transferable starting point for fine-tuning with limited target data.
We evaluate the data efficiency of fine-tuning DPA4-OpenMD using the training datasets of UniPero and DPA-SSE.
The UniPero dataset was developed to train a transferable potential for MD simulations of perovskite oxides and their solid solutions, including ferroelectric phase transitions~\cite{Wu23UniPero}.
The DPA-SSE dataset was developed to train a potential for accurate Li-ion transport predictions across sulfide electrolyte compositions~\cite{Wang25DPASSE}.
Both source datasets were constructed through concurrent learning, which uses uncertainty-guided selection to prioritize informative configurations for DFT labeling.
Iterative labeling and retraining continue until predefined accuracy criteria are met, yielding relatively compact datasets for their respective materials domains.
Fine-tuning with 20\% of the UniPero data brings both energy and force root-mean-square errors to within 6\% of those of the model trained from scratch on the full dataset (Fig.~\ref{fig:practicality}c).
Using 10\% of DPA-SSE reaches the corresponding full-data reference levels for both quantities (Fig.~\ref{fig:practicality}d).

The initial gains in energy accuracy are larger than those in force accuracy.
With 1\% of UniPero, the energy error decreases by a factor of approximately 24 relative to the pretrained model, whereas the force error decreases by a factor of 2.6.
The DPA-SSE curves show a similar separation, with substantial early reductions in energy error preceding comparable improvements in forces.
Because forces govern the MD trajectories, this distinction motivates assessing both quantities when selecting the amount of fine-tuning data.
The solid-electrolyte application below uses the model fine-tuned on 10\% of DPA-SSE to assess whether these improvements translate into more accurate room-temperature Li-ion diffusion coefficients (Fig.~\ref{fig:sse-application}).

\subsection*{Reducing lattice thermal conductivity in ScN through alloying}
\label{sec:scn-application}

\begin{figure}[!t]
\centering
\includegraphics[width=\textwidth]{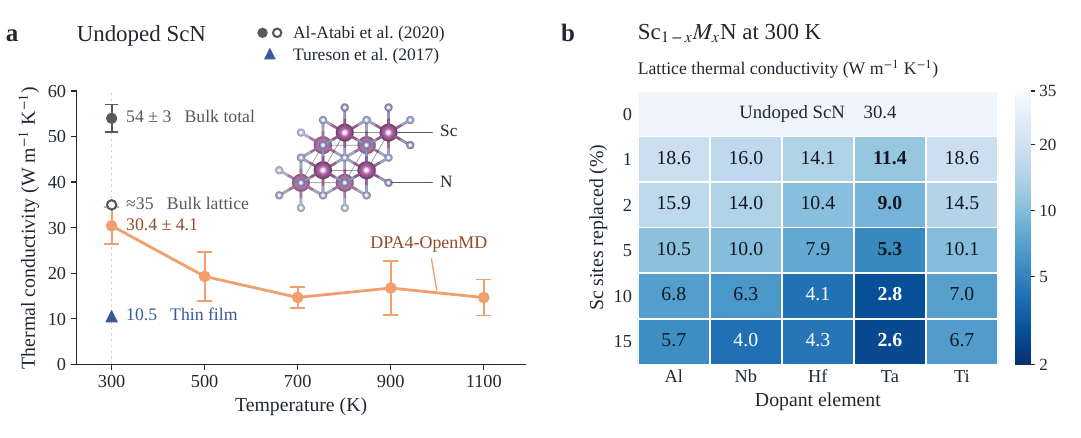}
\caption{\textbf{Reducing lattice thermal conductivity in ScN through alloying.}
\textbf{a,} Lattice thermal conductivity of ScN from 300 to 1100~K, calculated with pretrained DPA4-OpenMD without fine-tuning.
Error bars on the model predictions show the sample standard deviation across four production trajectories at each temperature, and the inset illustrates the rocksalt structure.
The filled gray circle shows the measured bulk total conductivity of $54\pm3$~W~m$^{-1}$~K$^{-1}$, with the reported uncertainty, and the open gray circle shows the estimated lattice contribution of approximately 35~W~m$^{-1}$~K$^{-1}$ from Al-Atabi et al.~\captioncite{AlAtabi2020BulkScN}.
The blue triangle denotes the thin-film reference of 10.5~W~m$^{-1}$~K$^{-1}$ from Tureson et al.~\captioncite{Tureson17p025116}.
\textbf{b,} Predicted lattice thermal conductivity of Sc$_{1-x}M_x$N at 300~K as a function of the percentage of Sc sites replaced by $M$.
Cells give mean conductivities on a logarithmic colour scale, with the lowest mean at each nonzero concentration in bold.
Each mean uses four production trajectories.
The top row gives the common undoped ScN reference.}
\label{fig:scn-transport}
\end{figure}

Scandium nitride (ScN) offers a high thermoelectric power factor, but its substantial lattice thermal conductivity limits its thermoelectric performance~\cite{Kerdsongpanya2011ScNPowerFactor,AlAtabi2020BulkScN}.
Experiments on Nb-alloyed ScN show that substitution on the Sc sublattice can reduce thermal conductivity~\cite{Tureson17p025116}, motivating the comparison of alternative alloying elements.
We use this materials problem to examine the direct application of DPA4-OpenMD across temperature and composition.
With the same pretrained model and no task-specific fine-tuning, we calculate lattice thermal conductivities of rocksalt ScN and Sc$_{1-x}M_x$N alloys using equilibrium MD and the Green--Kubo relation~\cite{Green1954Transport,Kubo1957Transport} (Fig.~\ref{fig:scn-transport}).

For pure ScN, the predicted lattice thermal conductivity decreases overall from $30.4\pm4.1$~W~m$^{-1}$~K$^{-1}$ at 300~K to $14.7\pm4.0$~W~m$^{-1}$~K$^{-1}$ at 1100~K (Fig.~\ref{fig:scn-transport}a).
This decreasing trend is qualitatively consistent with thermal conductivity measurements on undoped ScN thin films over 300--850~K~\cite{Saha2018ScNThermalTransport}.
Comparison with experiment requires separating lattice and electronic heat transport.
Al-Atabi et al. measured a bulk total conductivity of $54\pm3$~W~m$^{-1}$~K$^{-1}$ at room temperature and estimated an electronic contribution of approximately 19~W~m$^{-1}$~K$^{-1}$ using the Wiedemann--Franz relation~\cite{AlAtabi2020BulkScN}.
The resulting lattice contribution of approximately 35~W~m$^{-1}$~K$^{-1}$ is close to the DPA4-OpenMD prediction, which is about 13\% lower.
The lower room-temperature conductivity of 10.5~W~m$^{-1}$~K$^{-1}$ measured in ScN thin films~\cite{Tureson17p025116} may reflect additional phonon scattering at interfaces and grain boundaries, which are absent from our bulk simulations.

To quantify the effects of dopant species and concentration on lattice heat transport, we calculate the thermal conductivity of Sc$_{1-x}M_x$N ($M=$ Al, Nb, Hf, Ta or Ti) at 300~K for $0.01\leq x\leq0.15$ (Fig.~\ref{fig:scn-transport}b).
All five substitutions lower the predicted lattice conductivity, with values of 11.4--18.6~W~m$^{-1}$~K$^{-1}$ already at 1\% substitution.
Increasing the substitution fraction generally produces further suppression, and Ta gives the lowest mean conductivity at every nonzero concentration examined.
At 10\% substitution, the conductivities are $2.80\pm0.70$~W~m$^{-1}$~K$^{-1}$ for Ta, $6.83\pm0.90$~W~m$^{-1}$~K$^{-1}$ for Al, and $7.04\pm0.75$~W~m$^{-1}$~K$^{-1}$ for Ti.
The Ta mean is approximately 91\% below the undoped value.
The composition scan thus identifies substantial differences in the predicted effectiveness of the alloying elements.

Mass contrast provides a plausible contribution to the strong suppression by Ta, but it does not by itself account for the predicted dopant dependence.
Ti has a similar atomic mass to Sc yet substantially reduces the conductivity, while Hf and Ta have similar masses but yield different mean conductivities.
Finite-temperature MD thus provides a way to evaluate the thermal-transport response across dopant species and concentrations with a single pretrained potential.
These predictions can guide experimental alloy selection, identifying Ta-substituted ScN as a promising candidate for reducing lattice heat conduction.
Whether these candidates improve thermoelectric performance also depends on their electronic transport properties.

\subsection*{Predicting lithium-ion diffusion in solid electrolytes}
\label{sec:sse-application}

\begin{figure}[!t]
\centering
\includegraphics[width=\textwidth]{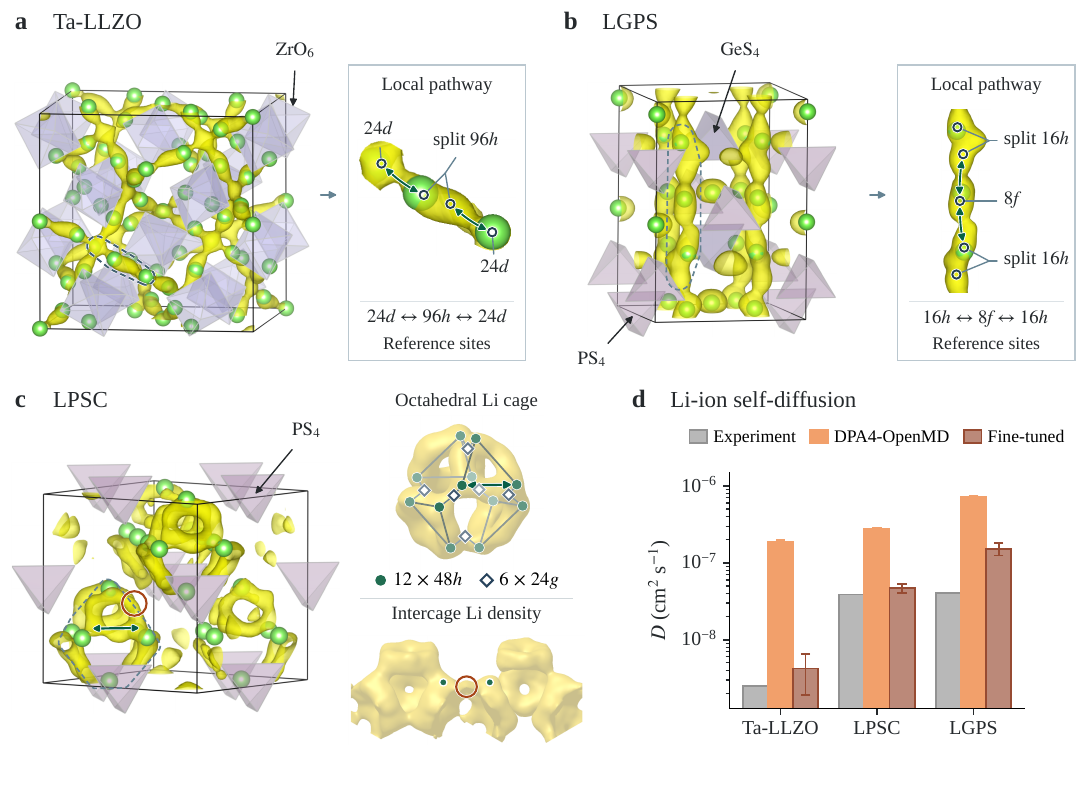}
\caption{\textbf{Lithium-ion pathways and self-diffusion in solid electrolytes at 300~K.}
\textbf{a--c,} Li probability density (yellow isosurfaces) from 20~ns MD trajectories in Ta-LLZO (\textbf{a}), LGPS (\textbf{b}) and LPSC (\textbf{c}).
Green spheres denote Li ions and green arrows mark local paths between crystallographic sites~\captioncite{Kataoka2019TaLLZO,Kuhn2013LGPSStructure,Tout2025LPSC,He2019CrystalFramework}.
The upper and lower insets in \textbf{c} show one cage and two adjacent cages at Li density isovalues of $2.5\times10^{-3}$ and $1.5\times10^{-3}$~\AA$^{-3}$, respectively.
Red-orange rings mark the same intercage junction in the crystal view and lower inset.
\textbf{d,} Li self-diffusion coefficients predicted by pretrained and fine-tuned DPA4-OpenMD alongside experimental reference values.
Error bars show one standard deviation.}
\label{fig:sse-application}
\end{figure}

Lithium superionic conductors enable rapid Li$^+$ transport through solid electrolytes and are key components of all-solid-state batteries~\cite{He17SIC}.
Understanding their site-to-site migration pathways provides a microscopic basis for interpreting ionic transport.
Li-ion diffusion is sensitive to the dimensions of the host lattice, which influence the geometry and energetics of migration pathways~\cite{Huang21DPGeneration,Qi21IonicTransport}.
For LGPS-type electrolytes, Huang et al. found that PBE overestimates equilibrium volumes, whereas PBEsol gives much closer agreement with experiment~\cite{Huang21DPGeneration}.
Because a universal MLIP can inherit structural biases from its DFT reference, these findings motivate fine-tuning the PBE-trained DPA4-OpenMD with PBEsol-labeled electrolyte data.
We use the published DPA-SSE dataset, which contains 54,771 configurations spanning 15 elements and 41 systems, including LGPS-type and argyrodite electrolytes, Li$_7$P$_3$S$_{11}$, related binary compounds such as Li$_2$O, and lithium metal~\cite{Wang25DPASSE}.

The learning curves on DPA-SSE show that fine-tuning is data-efficient, with a randomly selected 10\% subset reaching the energy and force accuracy of the reference model trained from scratch on the full dataset (Fig.~\ref{fig:practicality}d).
We use this fine-tuned model to assess room-temperature diffusion predictions for the oxide garnet Ta-substituted Li$_7$La$_3$Zr$_2$O$_{12}$ (Ta-LLZO) and the sulfide electrolytes Li$_{10}$GeP$_2$S$_{12}$ (LGPS) and Li$_6$PS$_5$Cl (LPSC).
For each material, Li-ion self-diffusion coefficients are calculated directly at 300~K from three 20~ns MD trajectories with different random seeds using both the pretrained model and its fine-tuned counterpart, with the mean and standard deviation reported for each model (Fig.~\ref{fig:sse-application}).
The crystal frameworks and Li-ion density isosurfaces illustrate the distinct atomic environments and regions sampled by Li ions in these electrolytes (Fig.~\ref{fig:sse-application}a--c).

Undoped LLZO is generally tetragonal at room temperature and transforms to the cubic phase upon heating to around 900~K~\cite{Larraz2013LLZO}.
Ta substitution can stabilize the cubic phase at room temperature~\cite{Kataoka2019TaLLZO}.
In cubic Ta-LLZO (Li$_{6.5}$La$_3$Zr$_{1.5}$Ta$_{0.5}$O$_{12}$), the simulated Li$^+$ density at 300~K traces paths between partially occupied sites within the framework of LaO$_8$ polyhedra and ZrO$_6$ octahedra (Fig.~\ref{fig:sse-application}a).
A Li ion can hop from a tetrahedral $24d$ site into a distorted octahedral cavity and from there to a neighboring $24d$ site.
Within the cavity, the ion can occupy either of two split $96h$ positions about 0.8~\AA{} apart~\cite{Kataoka2019TaLLZO,He2019CrystalFramework}.
In single crystals of the same composition, K{\"o}nigsreiter et al.\ attributed part of the $^{7}$Li nuclear magnetic resonance (NMR) relaxation signal to jumps between $24d$ and $96h$ sites~\cite{Koenigsreiter2026TaLLZO}.
These $24d\leftrightarrow96h\leftrightarrow24d$ segments connect in three dimensions, allowing successive hops to carry Li ions over long distances through the garnet.

LGPS adopts a tetragonal structure with space group $P4_2/nmc$.
Ge and P are tetrahedrally coordinated by S, with mixed Ge/P tetrahedral sites and separate P sites forming the framework around the interstitial Li$^+$ ions~\cite{Kuhn2013LGPSStructure}.
In each $c$-axis channel, the Li1 site is split over two $16h$ positions about 1.5~\AA{} apart, and a Li3 ($8f$) site links adjacent pairs~\cite{Kuhn2013LGPSStructure,He2019CrystalFramework}.
Li$^+$ migrates predominantly along these channels in the simulations (Fig.~\ref{fig:sse-application}b).
A 300~K trajectory from the pretrained model shows an individual Li ion hopping from one $16h$ site to the next through an $8f$ site (Supplementary Fig.~S5a).
This channel hop is consistent with the Li1--Li3 exchange inferred from variable-temperature $^{7}$Li NMR measurements~\cite{Marko2025LGPS}.
Less frequent transverse hops connect adjacent channels through Li4 ($4c$) sites along the $16h\rightarrow4c\rightarrow16h$ pathway of the crystallographic network~\cite{Kuhn2013LGPSStructure,He17SIC}.

LPSC has a cubic argyrodite structure ($F\bar{4}3m$) comprising isolated PS$_4$ tetrahedra and S$^{2-}$/Cl$^-$ anions.
Li$^+$ primarily occupies the nominally half-filled $48h$ sites, which form cages around the $4d$ anion positions, and S/Cl site disorder modifies the local environments and connectivity between cages~\cite{Hanghofer2019Argyrodites}.
The Li density follows the edges of an approximately octahedral cage, with a pair of $48h$ sites near each of its six vertices (Fig.~\ref{fig:sse-application}c).
Within a pair, a Li ion can exchange between the two $48h$ sites through the intervening $24g$ site, as seen in the 300~K single-ion trajectory in Supplementary Fig.~S5c.
Between neighboring pairs, continuous bands of Li density connect the nearest $48h$ sites along all twelve edges, which are symmetry-equivalent in the cubic reference structure.
Room-temperature neutron diffraction likewise shows Li density bridging neighboring sites within a cage~\cite{Schlenker2020LPSC}.
Nonzero Li probability density connects neighboring cages and, together with the positive long-time self-diffusion coefficient, demonstrates intercage diffusion at 300~K (Fig.~\ref{fig:sse-application}c,d).

Fine-tuning on 10\% of the PBEsol-labeled DPA-SSE dataset brings the predicted room-temperature diffusion coefficients closer to experiment for all three electrolytes and preserves the ordering of the reference values (Fig.~\ref{fig:sse-application}d).
The pretrained coefficients for Ta-LLZO, LPSC and LGPS are 74, 7.1 and 18 times their respective experimental reference values.
For LPSC, fine-tuning lowers the predicted coefficient from $2.76\times10^{-7}$ to $4.66\times10^{-8}$~cm$^2$~s$^{-1}$, about 20\% above the reported NMR value of $3.87\times10^{-8}$~cm$^2$~s$^{-1}$~\cite{Adeli2019ArgyroditeDiffusion,Ou2024LPSCDiffusion}.
The fine-tuned coefficients for Ta-LLZO and LGPS are $4.22\times10^{-9}$ and $1.52\times10^{-7}$~cm$^2$~s$^{-1}$, respectively, or 1.7 and 3.7 times their reference values~\cite{hayamizu20237li,kuhn2013tetragonal}.

Of the five elements in Ta-LLZO, only Li and O occur in DPA-SSE, whose 41 systems contain no La, Zr or Ta~\cite{Wang25DPASSE}.
The improved Li-ion diffusivity prediction for Ta-LLZO therefore illustrates transfer to a garnet composition absent from the fine-tuning dataset.

\section*{Discussion}

DPA4-OpenMD improves predictions of finite-temperature properties across materials while sustaining higher single-GPU throughput and accommodating larger simulation cells than the other models.
It generally matches or improves on the other universal MLIPs tested for the energetics of ion and vacancy migration, domain-wall motion, dislocation glide, stacking faults and polymorphic transformations.
The gains extend to solid--solid transitions driven by temperature or pressure and to melting points.
The model predicts lattice thermal conductivity with accuracy comparable to MACE-OMat across the 21 crystals tested.

To construct the OpenMD dataset, we ran MD simulations over a range of temperatures and pressures, starting from both database structures and crystals identified by structure searches.
We selected configurations from these trajectories for DFT labeling and added them to the existing training data.
OpenMD contains about 3.08\% as many labeled configurations as the training set used for DPA4-OMat (approximately 3.1 million versus 100.6 million)~\cite{DeepModeling26DPA4OMat}.
Training the same DPA4-Mini architecture on OpenMD improves the description of several defect energy profiles and solid--solid transitions and reduces the aggregate errors in melting points and lattice thermal conductivity.
Sampling the environments that diverse crystals visit as they distort, transform or become disordered thus offers a data-efficient route to universal potentials for finite-temperature MD.
The compact size of OpenMD could also make it feasible to recalculate energies, forces and stresses at a higher level of electronic-structure theory and test whether these labels improve finite-temperature predictions.

High-throughput MD can guide materials design by predicting how a target property varies with composition and temperature, helping to prioritize candidates for experimental testing.
Our screen for ScN alloys with low lattice thermal conductivity at 300~K covered five dopants at five nonzero concentrations each, with pure ScN as a common reference (Fig.~\ref{fig:scn-transport}b).
The Al, Ta and Ti series used four 2-ns production trajectories at each of five concentrations, giving 120~ns of production sampling for the three series.
Ta-substituted ScN had the lowest predicted mean conductivity at every nonzero concentration examined.
At 10\% substitution, its mean was 4.0 and 4.2~W~m$^{-1}$~K$^{-1}$ below those of the Al and Ti alloys, respectively.
At that concentration, the Al and Ti means differed by 0.21~W~m$^{-1}$~K$^{-1}$, less than the sample standard deviation for either alloy.

When a different exchange--correlation functional is needed, DPA4-OpenMD also provides a data-efficient starting point for fine-tuning.
Fine-tuned on 10\% of the PBEsol-labeled DPA-SSE dataset, the model matched the energy and force accuracy obtained by training from scratch on the full dataset (Fig.~\ref{fig:practicality}d).
The same model brought room-temperature Li-ion self-diffusion coefficients closer to experiment for all three electrolytes (Fig.~\ref{fig:sse-application}d).
The gain extended from two sulfides to the oxide garnet Ta-LLZO, although DPA-SSE contains no La, Zr or Ta~\cite{Wang25DPASSE}.
Such transfer suggests that a limited set of target-functional calculations can support transport predictions across electrolyte families, reducing the need for a separate reference dataset for each candidate composition.

\clearpage
\section*{Methods}
\label{sec:methods}

\subsection*{Concurrent learning}

OpenMD was constructed using a DP-GEN-based concurrent-learning workflow that integrated existing materials structures with iterative molecular dynamics (MD) exploration and density functional theory (DFT) labeling~\cite{Zhang20p107206}.
The initial training dataset comprised approximately 16,000 MPtrj structures~\cite{Deng23p1031}, each containing fewer than 32 atoms and having a maximum atomic force magnitude below 10~eV~\AA$^{-1}$, together with approximately 1.8 million structures from OpenCSP~\cite{Wang25OpenCSP}.
The initial pool for MD exploration contained approximately 64,000 structures: the 16,000 MPtrj structures, 20,000 structures randomly selected from OpenCSP, and 28,000 structures obtained through CALYPSO crystal structure searches~\cite{Wang12CALYPSO} using the OpenCSP model at external pressures of 0--10~GPa.
The DP-GEN concurrent-learning workflow comprised 130 iterations, each consisting of three stages:

\textit{(I) Training.}
At each iteration, four DPA models with identical architectures and training settings were trained on the current training dataset, using the initial dataset in the first iteration and independent random seeds for each model.
Each iteration comprised 100,000 training steps.

\textit{(II) Exploration.}
At each iteration, 2,000 structures were selected from the exploration pool as initial configurations, and each was used to initiate a 20~ps MD simulation at a randomly selected temperature and pressure within 50--4000~K and 0--10~GPa, respectively.
For each configuration generated during MD exploration, force uncertainty was defined as the maximum standard deviation in atomic-force predictions across the model ensemble.
Configurations with force uncertainty above 0.8~eV~\AA$^{-1}$ were excluded as unphysical configurations characterized by severe atomic overlaps or lattice distortions, which could cause numerical instabilities or prevent DFT calculations from converging.
The remaining configurations were ranked by force uncertainty, and 10,000 were randomly selected from the top 10\% for DFT labeling.

\textit{(III) Labeling.}
For DFT labeling in each iteration, we used ABACUS with a plane-wave basis set.
Exchange-correlation effects were treated using the Perdew--Burke--Ernzerhof (PBE) functional within the generalized gradient approximation (GGA)~\cite{perdew1996generalized}.
A Gaussian smearing width of 0.137~eV, a plane-wave energy cutoff of 1360~eV, and a Monkhorst--Pack $k$-point grid spacing of 0.15~\AA$^{-1}$ were used.
Convergence tests against calculations with higher cutoffs or denser $k$-point grids showed that the differences in energy, atomic forces, and virial tensors were within 0.001~eV/atom, 0.020~eV~\AA$^{-1}$, and 0.020~eV/atom, respectively.
Pseudopotentials were taken from the Optimized Norm-Conserving Vanderbilt (ONCV) set and the PseudoDojo library~\cite{schlipf2015optimization,van2018pseudodojo}.
Supplementary Table~S1 lists the pseudopotential file used for each element.
Configurations with converged DFT calculations and a maximum atomic force magnitude below 20~eV~\AA$^{-1}$ were added to the training dataset for the next iteration.

By the end of the 130th iteration, the 95th percentile of the force uncertainty had decreased to approximately 0.27~eV~\AA$^{-1}$.
The workflow generated approximately 1.27 million additional DFT-labeled configurations, bringing the final dataset to approximately 3.1 million configurations.

\subsection*{Dataset statistics}
The OpenMD distributions in Fig.~\ref{fig:framework}c describe the labeled MD-generated training subset.
Atom-count distributions were calculated from frequency tables containing 1,274,627 OpenMD configurations and 101,643,219 OMat24 configurations, with summary statistics weighted by these frequencies.
Force distributions use all atomic-force magnitudes in a separate random sample of 2,000 configurations per dataset, drawn with seed 42.
Pressure distributions pool two samples of 200,000 configuration records per dataset, drawn with seeds 1 and 2, yielding 400,000 records per dataset.
Histograms are unsmoothed and normalized separately for each dataset, per configuration for atom counts and pressure and per atom for forces.
The probability density in each bin is the number of observations divided by the total number of observations and the bin width.

All density axes are logarithmic, and bins with density below $10^{-5}$ are omitted from the display.
The displayed atom-count and pressure ranges are 0--102 atoms and $-60$ to $160$~GPa, respectively.
Normalization retains all observations, including those in omitted bins or outside the displayed ranges.
The force axis is linear up to $1$~eV~\AA$^{-1}$ and logarithmic above it, retaining zero forces.
Pressure is calculated as $P=-\mathrm{Tr}(\sigma)/3$ for tensile-positive DFT stress.
This quantity excludes the ionic kinetic contribution and is distinct from the target sampling pressure in Fig.~\ref{fig:framework}a.

\subsection*{DPA4-OpenMD training scheme.}
The DPA4-OpenMD model uses the SeZM architecture with a cutoff radius of 6.0~\AA  and a neighbor-selection setting of 416.
Its descriptor has 32 channels and 16 radial basis functions, with angular parameters $l_{\max}=2$ and $m_{\max}=1$.
The descriptor comprises two blocks and three SO(2) layers, and uses a degree-channel radial SO(2) representation with rank 1.
The model supports 118 chemical elements, from H to Og.

The model was trained for 100 epochs using mean absolute error (MAE) losses for energy, forces, and virials, with fixed prefactors of 20, 20, and 5, respectively.
The HybridMuon optimizer was used with a weight decay of $1\times10^{-3}$.
The learning rate followed a cosine decay from $1\times10^{-3}$ to $1\times10^{-6}$, with a warm-up over the first 0.3\% of training starting at 20\% of the initial learning rate.
Table~\ref{tab:training-errors} summarizes the errors on the training and validation sets.

\begin{table}[!ht]
\centering
\caption{\textbf{Training and validation errors for DPA4-OpenMD.}
MAE and RMSE denote the mean absolute error and root-mean-square error, respectively.}
\label{tab:training-errors}
\small
\singlespacing
\setlength{\tabcolsep}{3pt}
\renewcommand{\arraystretch}{1.15}
\begin{tabular*}{\linewidth}{@{\extracolsep{\fill}}lcccccc@{}}
\toprule
& \multicolumn{2}{c}{Energy per atom (meV)}
  & \multicolumn{2}{c}{Force (meV/\AA)}
  & \multicolumn{2}{c}{Virial per atom (meV)} \\
\cmidrule(lr){2-3}\cmidrule(lr){4-5}\cmidrule(l){6-7}
Metric & Training & Validation & Training & Validation & Training & Validation \\
\midrule
MAE  & 16.1 & 16.4 & 85.1 & 87.9 & 33.9 & 34.4 \\
RMSE & 28.0 & 25.4 & 147  & 153  & 63.1 & 63.2 \\
\bottomrule
\end{tabular*}
\end{table}

\subsection*{Defect energetics and migration pathways}

We used DFT to calculate the energy profile for Cu-vacancy migration in ordered \mbox{$\beta^\prime$-CuZn} (Fig.~\ref{fig:defect-energetics}a) and the generalized stacking-fault energy curve for ZrC (Fig.~\ref{fig:defect-energetics}f).
The DFT profiles in Fig.~\ref{fig:defect-energetics}b--e were taken from published studies of HfO$_{2-\delta}$~\cite{Wu23p144102}, 3C-SiC~\cite{eddin2012first}, W~\cite{szlachta2014accuracy,ventelon2013ab,samolyuk2013influence} and Al$_{0.75}$Sc$_{0.25}$N~\cite{huang2026atomistic}.

We performed DFT calculations for CuZn and ZrC in VASP~\cite{Kresse96p11169,Kresse96p15}.
For CuZn, we used the PBE exchange-correlation functional~\cite{perdew1996generalized} and the projector augmented-wave method~\cite{Kresse99p1758}.
The 15-atom supercell was modeled with a plane-wave energy cutoff of 500~eV and a $\Gamma$-centered $8\times8\times8$ $k$-point mesh.
We optimized the Cu-vacancy migration path using the climbing-image nudged elastic band (CI-NEB) method~\cite{Henkelman00p9901} with seven intermediate images.
The force tolerances were 0.01~eV~\AA$^{-1}$ for endpoint relaxation and 0.02~eV~\AA$^{-1}$ for CI-NEB optimization.
For ZrC, DFT calculations were performed using a 24-atom supercell with a plane-wave energy cutoff of 520~eV.
The electronic convergence threshold was \mbox{$1.2\times10^{-3}$~eV} per supercell.
Brillouin-zone integration used the tetrahedron method with Bl{\"o}chl corrections.
At each of the 11 imposed shear displacements, we relaxed the atomic positions along $z$ using the conjugate-gradient method while keeping the in-plane coordinates and cell vectors fixed.

For the MLIP calculations in Fig.~\ref{fig:defect-energetics}a--e, we optimized the minimum-energy paths using CI-NEB with improved tangents as implemented in the Atomic Simulation Environment (ASE).
Each MLIP supplied energies and forces through its ASE calculator.
For each model, the initial and final configurations were relaxed independently and then fixed during the NEB optimization.
Periodic boundary conditions were applied in all three directions, and the cell vectors were kept fixed during the NEB calculations.
Each MLIP NEB path contained 16--20 images, including both endpoints.
The initial path was generated by linearly interpolating between the model-relaxed endpoints using the periodic minimum-image convention, followed by image-dependent pair-potential (IDPP) interpolation.
The IDPP optimization used a force tolerance of 0.01~eV~\AA$^{-1}$ and a maximum of 500 optimization steps.
The band was first optimized without a climbing image, after which the climbing-image treatment was activated to refine the highest-energy configuration.
Both stages used the fast inertial relaxation engine (FIRE) optimizer, a spring constant of 1.0~eV~\AA$^{-2}$, and a maximum displacement of 0.02~\AA{} per step.
NEB convergence was defined as the maximum Euclidean norm of the full $3N$-component NEB force vector over all intermediate images.
The standard force-convergence threshold was 0.02~eV~\AA$^{-1}$.
Endpoint relaxation used the corresponding convergence threshold, with the norm of the full $3N$-component atomic-force vector as the criterion.
Convergence was finally checked by independently recalculating the forces along the optimized path.
For each independently optimized NEB path, the reaction coordinate was defined as the cumulative path length normalized by the total path length.

For ZrC, we used ASE to calculate the generalized stacking-fault energy with each MLIP in a periodic 24-atom supercell with fixed cell vectors.
For each model, the endpoints were independently relaxed using FIRE, and 11 shear configurations were generated by translating the 12 atoms with initial fractional $z>0.5$ along $+\mathbf{b}$, with displacement fractions from 0 to 1 in increments of 0.1.
Each intermediate configuration was relaxed independently, allowing atomic motion only along $z$ while keeping the in-plane coordinates and cell vectors fixed.
Relaxation was considered converged when the norm of the full constrained $3N$-component force vector fell below 0.02~eV~\AA$^{-1}$.
The stacking-fault energy was calculated as $\gamma(u)=[E(u)-E(0)]/A$, where $A=|\mathbf{a}\times\mathbf{b}|$ is the slip-plane area, with one internal slip plane included.

\subsection*{Phase transitions and melting points}
We examined phase transitions using sequential temperature scans in the isothermal--isobaric ($NPT$) ensemble with a 1-fs time step.
Temperature and pressure were controlled using a Nos\'{e}--Hoover thermostat and barostat with damping times of 0.1 and 1.0~ps, respectively.

For Hf$_{1-x}$Zr$_x$O$_2$ (HZO), the stoichiometric starting supercells had the polar orthorhombic $Pca2_1$ structure and contained 5,760 atoms.
Hf and Zr were randomly assigned to the cation sites at the prescribed Zr fraction $x$.
The oxygen-vacancy concentration was defined as the number of removed oxygen atoms divided by the total number of oxygen sites in the stoichiometric supercell.
Oxygen vacancies were introduced by removing oxygen atoms from randomly selected sites in the periodic supercell.
Temperature scans ran from 100 to 1200~K in 100-K increments.
We identified the $Pca2_1 \rightarrow P4_2/nmc$ transition from the conventional-cell lattice parameters and the local polar displacements of the oxygen atoms.
The orthorhombic phase has three distinct lattice parameters ($a \ne b \ne c$) and a finite polar displacement on one of its two oxygen sublattices, corresponding to half of the oxygen sites in the ideal structure.
The tetragonal phase has $a=b<c$, and the local polar oxygen displacement vanishes in the average structure.
In the HZO transition-temperature data, entries at 100~K indicate $T_{\mathrm{c}}<100$~K, below the lower limit of the heating scans.

The periodic supercells contained 1,536 atoms for LLZO and 1,728 atoms for PbSe.
For LLZO, simulations were performed at 0~GPa from 300 to 1200~K in 100-K increments; each temperature point included 50~ps of equilibration followed by 50~ps of sampling.
At each temperature, the final configuration from the preceding, lower-temperature simulation was used as the initial structure.
For PbSe, temperature scans from 100 to 1200~K in 100-K increments were performed separately at each target pressure.
At each temperature and pressure, the system was equilibrated for 100~ps and then sampled for a further 100~ps.
The final configuration at each temperature served as the initial structure for the next temperature in the scan.

Melting temperatures were determined from solid--liquid coexistence simulations~\cite{Morris1994Melting,MorrisSong2002Coexistence} using supercells containing approximately 2,000--3,000 atoms.
At each trial temperature, the two-phase system was equilibrated for 70~ps and then sampled for 30~ps in the isothermal--isobaric ($NPT$) ensemble at 1~bar, with a time step of 1~fs and the same thermostat and barostat damping times.
The temperature was varied in 20-K increments, and the melting-transition interval was identified from the change in the temperature dependence of the mean-squared displacement.
The melting temperature, $T_{\mathrm{m}}$, was defined as the midpoint of this interval, and the half-width of 10~K was taken as its uncertainty.

\subsection*{Lattice thermal conductivity}
Lattice thermal conductivities at 300~K were evaluated using equilibrium MD simulations in periodic supercells of at least 4,000 atoms, with an integration time step of 2~fs.
Before production, each system underwent 100~ps of equilibration in the isothermal--isobaric ($NPT$) ensemble, followed by 100~ps in the canonical ($NVT$) ensemble.
For each material, four independent production trajectories were generated in the microcanonical ($NVE$) ensemble, with individual durations ranging from 4 to 12~ns.
Heat currents were recorded at 20-fs intervals, and the lattice thermal conductivity was obtained from the Green--Kubo expression,
\begin{equation}
    \kappa_{\mathrm{L}}
    = \frac{1}{3Vk_{\mathrm{B}}T^{2}}
    \int_{0}^{\tau}
    \left\langle \mathbf{J}(0)\cdot\mathbf{J}(t) \right\rangle\,\mathrm{d}t,
    \label{eq:benchmark-green-kubo}
\end{equation}
where $\mathbf{J}(t)$ denotes the total heat-current vector, $V$ is the supercell volume, $T$ is the average temperature during production, and $k_{\mathrm{B}}$ is Boltzmann's constant.
The brackets indicate averaging over different time origins within an individual trajectory.
Summation over the three Cartesian components through the dot product yields the isotropic conductivity, $(\kappa_{xx}+\kappa_{yy}+\kappa_{zz})/3$.
The correlation-time cutoff $\tau$ was chosen between 40 and 120~ps, depending on the material.
We report the mean conductivity and the sample standard deviation $s$ across the four independent trajectories.
At each production time in Fig.~\ref{fig:practicality}b, the shaded band shows this standard deviation and the estimated standard error of the mean is $s/\sqrt{4}$.

\subsection*{Inference throughput}
We measured the throughput of energy and force evaluations on a single NVIDIA H20 GPU with approximately 95.6~GiB of device memory (Fig.~\ref{fig:practicality}a).
All four models used float32 precision.
Supplementary Table~S5 lists the software versions used for each model.

Periodic LLZO supercells were generated from a unit cell with lattice parameters $a=b=13.24$~\AA{} and $c=12.70$~\AA{}, with all three cell angles equal to $90^\circ$.
Target atom counts started at 192 and doubled until the first out-of-memory (OOM) result.
The interval between the last successful and first OOM targets was then refined through up to three bisection trials, increasing the lower bound after a successful evaluation and decreasing the upper bound after an OOM result.
For the system-size comparison, we report the largest successfully evaluated cell for each model.
The reported system sizes are the actual atom counts of the generated supercells.
The largest successful and recorded OOM sizes are listed in Supplementary Table~S4.

At each size, 10 untimed warm-up evaluations preceded 100 timed evaluations of the same structure.
The ASE calculator cache was reset before each evaluation, and CUDA operations were synchronized immediately before and after each timed energy-and-force evaluation.
Wall-clock timing included the calculator calls and neighbor-list construction, while model loading, warm-up evaluations and supercell generation were outside the timed region.
Throughput was calculated as $N/\overline{t}$, where $N$ is the actual number of atoms in the generated supercell and $\overline{t}$ is the mean evaluation time in milliseconds, giving units of atoms~ms$^{-1}$.
We estimated each model's saturated throughput by averaging the measured throughputs at its two largest successfully evaluated system sizes.
Between these sizes, throughput changed by at most 1.3\% for DPA4-OpenMD, MACE-OMat and PET-MAD, whereas MatterSim throughput still increased by 5.7\% (Supplementary Table~S4).

\subsection*{Lattice thermal conductivity of ScN alloys}
The thermal conductivities of ScN and Sc$_{1-x}M_x$N ($M=$ Al, Nb, Hf, Ta or Ti) in Fig.~\ref{fig:scn-transport} were evaluated using the Green--Kubo relation in Eq.~\eqref{eq:benchmark-green-kubo}.
For ScN and all alloy compositions, periodic 6000-atom supercells were equilibrated at 300~K for 100~ps in the $NPT$ ensemble at 1~bar, followed by 100~ps in the $NVT$ ensemble.
During the $NPT$ stage, a Nos\'e--Hoover thermostat and barostat were used with damping times of 0.2 and 2~ps, respectively; the subsequent $NVT$ stage used the thermostat with a damping time of 0.2~ps. Each $NVE$ production trajectory lasted 2~ns with a time step of 2~fs, and the heat-current autocorrelation functions were integrated over approximately 40~ps.
For each temperature in pure ScN and each composition in the alloy series, we calculated the mean and sample standard deviation across four production trajectories.
For the Al, Ta and Ti series, we used trajectories numbered 1--4 at each composition, each initialized with a different random seed.

\subsection*{Fine-tuning for lithium-ion diffusion}
DPA4-OpenMD was fine-tuned on a randomly selected 10\% subset of the published DPA-SSE dataset~\cite{Wang25DPASSE}.
The same checkpoint was used for LLZO, LPSC and LGPS in Fig.~\ref{fig:sse-application} and corresponds to the 10\% data point in Fig.~\ref{fig:practicality}d.
The source dataset covers Li, B, O, Al, Si, P, S, Cl, Ga, Ge, As, Br, Sn, Sb and I and contains no LLZO configurations or La, Zr or Ta atoms.
DPA-SSE uses PBEsol labels, whereas OpenMD uses PBE, so fine-tuning changes both the training coverage and the DFT reference.
The fine-tuning data were split into training and validation sets in an 8:2 ratio using \texttt{np.random.seed(42)}.
Training used the \texttt{HybridMuon} optimizer with an initial learning rate of $7.5\times10^{-4}$ and a final learning rate of $1\times10^{-6}$.
The model was trained with the \texttt{ener} type and an MAE loss, using weights of 20 for both energy and force and 5 for virial.
For each quantity, the start and limit weights were set to the same value and remained constant during training.
The model was trained for 60 epochs.

\subsection*{Solid-state electrolyte simulations}
Li-ion transport in Ta-LLZO, LPSC and LGPS was simulated at 300~K using DPA4-OpenMD and its fine-tuned counterpart in LAMMPS through the DeePMD interface.
Periodic boundary conditions were applied in all three directions.
The corresponding supercells contained 1,504 atoms for Ta-LLZO, 1,404 atoms for LPSC and 1,350 atoms for LGPS.
Each system was first equilibrated for 100~ps in the $NPT$ ensemble at 1~bar with isotropic pressure coupling, followed by 20~ns of $NVT$ production sampling.
For each material and each model, three production trajectories were initialized with different random seeds, and the reported diffusivities are their mean and standard deviation.
The integration time step was 2~fs.
Nos\'e--Hoover thermostat and barostat damping times were 0.2 and 2~ps, respectively.
The Li-ion mean-square displacement (MSD) was recorded every 0.2~ps, and atomic configurations were saved every 20~ps for analysis of Li-ion density distributions.
For the LPSC insets in Fig.~\ref{fig:sse-application}c, we normalized the Li probability density to unit integral over the simulation cell and defined each cage as the region closest to its $4d$ centre under periodic boundary conditions.
We assigned the crystallographic $48h$ and $24g$ sites to their nearest cage centre and connected the closest $48h$ sites of neighboring doublets.
We rendered the upper isosurface within one cage and the lower isosurface within the combined volumes of two adjacent cages.
At the lower isovalue, we identified voxels on the shared face that could be reached from a $48h$ site in each cage through face-sharing voxels at or above the threshold.
The rings mark the highest-density voxel among these shared-face voxels.

Li-ion self-diffusion coefficients were obtained from the slope of the linear, long-time regime of the MSD using the three-dimensional Einstein relation, $D_{\mathrm{Li}}=\frac{1}{6}\,\mathrm{d}\mathrm{MSD}(t)/\mathrm{d}t$.
The MSD was averaged over all Li ions using unwrapped atomic coordinates.
The experimental Ta-LLZO and LGPS reference diffusivities were obtained from $^7$Li pulsed-field-gradient NMR echo attenuation using the Stejskal--Tanner relation.
For Ta-LLZO, the reference value of $2.5\times10^{-9}$~cm$^2$~s$^{-1}$ corresponds to the measurement at 28~$^\circ$C with a diffusion time of 100~ms~\cite{hayamizu20237li}.
For LGPS, the reference value of approximately $4.1\times10^{-8}$~cm$^2$~s$^{-1}$ is taken from the near-300~K data in Fig.~2B of ref.~\cite{kuhn2013tetragonal}.

\clearpage
\captionreferences
\begin{singlespace}
\setlength{\bibsep}{6pt}
\renewcommand{\bibfont}{\raggedright\interlinepenalty=10000\relax}
\urlstyle{same}
\bibliographystyle{sciadv}
\bibliography{SL}
\end{singlespace}

\clearpage
\section*{Acknowledgments}
\paragraph*{Funding:}
Y.N.W., X.Y.W., and H.W. acknowledge support from the National Natural Science Foundation of China under Grant No.~12561160120, with additional funding for Y.N.W. (Grant No.~52671032), X.Y.W. (Grant No.~12404004), and H.W. (Grant No.~12525113).
H.W. also acknowledges support from the National Key R\&D Program of China (Grant No.~2022YFA1004300).
S.L. acknowledges support from the Zhejiang Provincial Natural Science Foundation of China (Grant No.~LR25A040004).

\paragraph*{Author contributions:}
H.W. conceived and designed the research.
J.W., Y.N.W., X.Y.W., J.W.H., S.L. and T.C.L. performed the calculations and analyzed the data.
J.W. and H.W. wrote the original draft of the manuscript.
All authors discussed the results, reviewed and edited the manuscript, and approved the final version.

\paragraph*{Data, code, and materials availability:}
\newcommand{\openMDDataURL}{https://www.aissquare.com/datasets/detail?pageType=datasets&name=OpenMD&id=454}
\newcommand{\openMDModelURL}{https://www.aissquare.com/models/detail?pageType=models&name=DPA4-OpenMD&id=453}
AIS Square hosts \href{\openMDDataURL}{OpenMD-data} and the \href{\openMDModelURL}{\mbox{DPA4-OpenMD}} model.
OpenMD-data includes configurations sampled from MD simulations of chemically diverse materials at \mbox{50--4000~K} and \mbox{0--10~GPa}.
Each entry provides atomic coordinates, lattice vectors, the total energy, the force on each atom and the virial tensor.
\href{https://www.aissquare.com/datasets/detail?pageType=datasets&name=OpenMD&id=454}{OpenMD-data} and the \href{https://www.aissquare.com/models/detail?pageType=models&name=DPA4-OpenMD&id=453}{DPA4-OpenMD} model are also available from AIS Square.
The records for both datasets include the pseudopotential files used for DFT labeling.
The source code for \href{https://github.com/deepmodeling/dpgen}{DP-GEN}, \href{https://github.com/deepmodeling/abacus-develop}{ABACUS}, \href{https://github.com/deepmodeling/deepmd-kit}{DeePMD-kit} and \href{https://github.com/lammps/lammps}{LAMMPS} is publicly available on GitHub.

\subsection*{Supplementary Materials}
Supplementary Text\\
Figs.~S1 to~S5\\
Tables~S1 to~S5

\end{document}